\documentclass[aip,jcp,reprint,superscriptaddress,nofootinbib,floatfix]{revtex4-2}
\usepackage{amsmath,amssymb,mathtools}
\usepackage{graphicx,booktabs}
\usepackage[colorlinks=true,allcolors=blue]{hyperref}
\usepackage{microtype}
\newcommand{\Atot}{A_{\mathrm{tot}}}
\newcommand{\kb}{k_{\mathrm B}}
\newcommand{\xx}{\boldsymbol{x}}
\newcommand{\rr}{\boldsymbol{r}}
\newcommand{\cc}{\boldsymbol{c}}
\newcommand{\zz}{\boldsymbol{z}}
\newcommand{\jj}{\boldsymbol{j}}
\newcommand{\Hs}{\mathsf{H}}
\newcommand{\avg}[1]{\langle #1\rangle}
\newcommand{\Oo}{\mathcal{O}}
\begin{document}
\title{Volume oscillations sustain more replicating templates than any equilibrium in a reversible autocatalytic network}
\author{Andrew Shiller}
\affiliation{Department of Chemistry, University of North Carolina at Chapel Hill, Chapel Hill, North Carolina 27599, USA}
\author{Vincent Du}
\affiliation{Department of Chemistry, University of North Carolina at Chapel Hill, Chapel Hill, North Carolina 27599, USA}
\author{Zhiyue Lu}
\email{zhiyuelu@unc.edu}
\affiliation{Department of Chemistry, University of North Carolina at Chapel Hill, Chapel Hill, North Carolina 27599, USA}
\date{\today}
\begin{abstract}
Can a periodic change of volume, as in wet--dry cycles on the early Earth, serve as a thermodynamic resource that sustains self-replicating polymers beyond what any equilibrium allows? Our minimal model is a closed, isothermal mixture in which a polymer (the template) binds three monomers (the food) and the loaded complex divides into two templates. Every step is reversible, so a cycle-averaged template number (free plus loaded) above the largest equilibrium value in the volume range requires work from the cycle. We find such an excess. It arises because division of a loaded complex is unimolecular, whereas fusion of two templates, the only step that removes a template, is bimolecular and is slowed by expansion: material assembled during compression divides into more templates during expansion. For the sinusoidal cycle studied here, the excess reaches $9.5\%$ when the driving period is comparable to the chemical relaxation times. A second-order calculation shows that this enhancement persists for arbitrarily small oscillations about the optimal static volume at suitable frequencies. The mechanism can also sustain templates whose formation from food is uphill in standard free energy. In the periodic steady state of the four-reaction network, the net flux of every reaction averages to zero over a cycle and all supplied work is dissipated, while the cycle-averaged template abundance stays above its largest equilibrium value at constant volume.
\end{abstract}
\maketitle

\section{Introduction}
In studies of the origin of life, it is usually assumed that high-free-energy molecules accumulated through prebiotic reactions that were powered by thermodynamic driving forces, that is, by resources that can hold the chemistry away from equilibrium. Such driving forces could come, for example, from lightning discharges or from submarine hydrothermal vents.\cite{Miller1953,Martin2008}
Indeed, such local nonequilibrium conditions could drive prebiotic reactions uphill on the free-energy landscape. Environmental cycles, however, may be another prominent, and global, type of thermodynamic driving force. For example, wet--dry cycles promote peptide formation,\cite{Forsythe2015} freeze--thaw cycles combine nucleotide activation with RNA copying,\cite{ZhangSzostak2022} temperature or pH cycles assist strand separation and replication,\cite{Edeleva2019,Attwater2025} and thermal gradients and thermal cycles drive replication and accumulation in laboratory reactors.\cite{Mast2010,Kreysing2015,Salditt2020} 

Template-directed replication and models of autocatalytic polymer growth provide a starting point for studying how template populations accumulate.\cite{Sievers1994,Szostak2001,Guseva2017,Kocher2023,Blokhuis2020} The central question is whether environmental cycling can enhance template accumulation beyond what is attainable at \emph{every} constant environmental condition in the physically allowed range. Here we address this question for a periodic change of volume at constant temperature, as occurs in a wet--dry cycle. Related questions have been studied in wet--dry polymerization,\cite{Higgs2016,RossDeamer2016} in studies of chemical turnover under wet--dry cycling,\cite{Haugerud2024} and in reactor engineering, where periodic operation can sometimes outperform the optimal steady state.\cite{HornLin1967,Bailey1974,Silveston2013} Previous work has shown that time-dependent driving can shift molecular populations through kinetic asymmetry,\cite{Astumian1989,AstumianRobertson1993,Astumian2018,Astumian2019} including in oscillation-driven catalysis.\cite{ZhangDuLu2023,ZhangLu2023} The distinction here is the comparison with the \emph{largest} equilibrium population across the entire volume range. Moreover, the enhanced quantity is the number of templates present, not a net flow of material through a reaction pathway: the average net flux of each reaction over a complete cycle is zero.

\section{Model: Autocatalytic self-replicator}
\label{sec:model}
\begin{figure*}[t]
 \centering\includegraphics[width=0.97\textwidth]{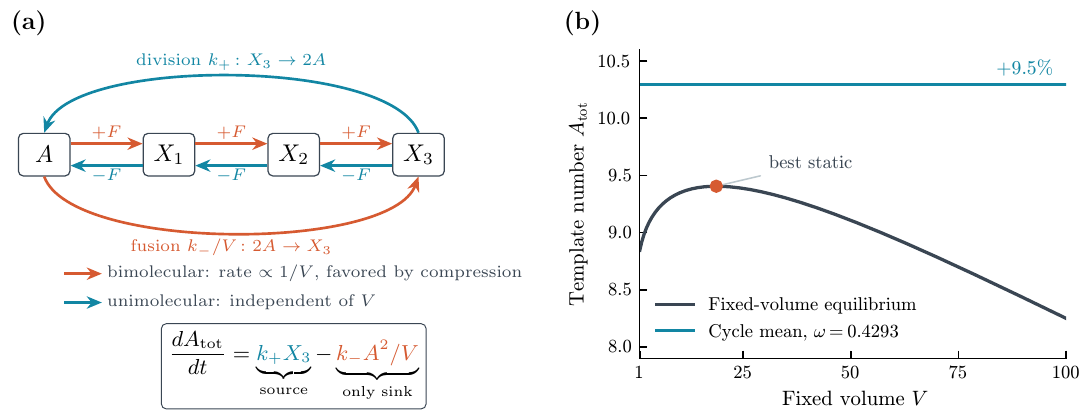}
 \caption{Model and main result. (a) Reaction network. A free template $A$ binds three food units $F$ one at a time, forming the loaded complexes $X_1$, $X_2$, and $X_3$; the fully loaded complex $X_3$ divides into two free templates. The bimolecular steps (orange), including the fusion of two templates, become faster under compression; division and unloading (teal) are unimolecular and do not depend directly on volume. (b) Equilibrium template number $\Atot$ (free plus loaded templates) at fixed volume $V$. For $1\le V\le100$ its largest value is $9.41$, at $V_*=18.8$. Under the sinusoidal volume cycle of Eq.~\eqref{eq:protocol} at $\omega=0.4293$, the cycle-averaged template number is $9.5\%$ higher than this value. Table~\ref{tab:observables} compares other observables with their own best static values.}
 \label{fig:main}
\end{figure*}

In this paper, we study a fully reversible self-replication network in a closed system, as illustrated in Fig.~\ref{fig:main}(a). The system includes self-replicating autocatalysts, referred to as free templates $A$. The templates replicate by consuming free monomers, referred to as food units $F$. Binding of food units to a template produces loaded complexes $X_i\equiv AF_i$, where $i$ counts the food units bound to the template. For illustration, a free template contains material equivalent to three food units. To replicate, it binds three additional food units, passing through $X_1$, $X_2$, and $X_3$, before the fully loaded complex divides into two free templates:
\begin{align}
 A+F&\xrightleftharpoons[k_{-1}]{k_1}X_1,
 &X_1+F&\xrightleftharpoons[k_{-2}]{k_2}X_2,\nonumber\\
 X_2+F&\xrightleftharpoons[k_{-3}]{k_3}X_3,
 &X_3&\xrightleftharpoons[k_-]{k_+}2A.
 \label{eq:network}
\end{align}
Here the template is a self-replicator: the overall reaction $A+3F\rightarrow2A$ turns one template into two, so the network is autocatalytic in the stoichiometric sense.\cite{Blokhuis2020} We call the reverse of the division step fusion: two free templates combine to form one $X_3$ complex. Specifically, $X_3 \rightarrow 2A$ represents template division, while $2A \rightarrow X_3$ represents fusion. Including this reverse step allows the replication pathway to satisfy detailed balance at fixed volume. Retaining the fusion step is important for thermodynamic consistency.\cite{Kolchinsky2024}

To study the effect of volume oscillation, we keep the temperature and the reaction rate constants fixed and let only the volume of the system vary in time. At each fixed volume, the dynamics satisfy detailed balance, so the system relaxes to an equilibrium in which every forward reaction is balanced by its reverse. Furthermore, in the minimal model, we do not include the direct $A\rightleftharpoons3F$ assembly reaction. As a result, food alone cannot generate a template, and replication requires a nonzero initial template seed. The supplementary material examines a reversible extension that adds this pathway and retains the main result.

To follow the composition while the volume changes, we use the \emph{amounts} of the species rather than their concentrations. An amount changes only when a reaction occurs, whereas a concentration also changes whenever the volume changes. We use the same symbol for a species and for its amount, so $A$ denotes the amount of free templates and $A/V$ their concentration. All quantities are dimensionless: an amount $n_s$ of species $s$ corresponds to $N_0n_s$ molecules, the physical volume is $V_0V$, time is measured in units of $t_0$, and concentrations are measured relative to $c^\circ=N_0/V_0$. In terms of amounts, the rate of a reaction between two molecules carries a factor $1/V$, whereas the rate of a reaction of a single molecule does not. With $j_i$ denoting the forward rate minus the reverse rate of step $i$, the net reaction fluxes are
\begin{align}
 j_1&=k_1AF/V-k_{-1}X_1,\nonumber\\
 j_2&=k_2X_1F/V-k_{-2}X_2,\nonumber\\
 j_3&=k_3X_2F/V-k_{-3}X_3,\nonumber\\
 j_4&=k_+X_3-k_-A^2/V,
 \label{eq:fluxes}
\end{align}
where the combinatorial factor associated with the two identical templates in fusion is absorbed into $k_-$. The amounts evolve according to
\begin{equation}
 \dot{\xx}=S\jj,\qquad
 S=\begin{pmatrix}-1&0&0&2\\1&-1&0&0\\0&1&-1&0\\0&0&1&-1\end{pmatrix},
 \label{eq:ode}
\end{equation}
with $\xx=(A,X_1,X_2,X_3)^\mathsf{T}$. No molecule enters or leaves the system, so the total amount of food units is conserved. A free template contains three food units, and a complex $X_i$ contains $3+i$, which gives
\begin{equation}
 M=F+3A+4X_1+5X_2+6X_3.
 \label{eq:mass}
\end{equation}
The amount of free food, $F=M-3A-4X_1-5X_2-6X_3$, therefore follows from $\xx$ and the constant $M$.

We characterize the composition by three observables:
\begin{align}
 \Atot&=A+X_1+X_2+X_3,\nonumber\\
 B&=3A+4X_1+5X_2+6X_3=M-F,\nonumber\\
 L&=X_1+2X_2+3X_3,\qquad B=3\Atot+L.
 \label{eq:observables}
\end{align}
The template number $\Atot$ counts all templates, free or loaded. The assembled mass $B$ is the amount of food units contained in these molecules, and the bound food $L$ is the amount of food units that are bound to templates in the loaded complexes. A loading or unloading reaction changes $B$ but not $\Atot$; only division and fusion reactions change the number of templates. Consequently, Eq.~\eqref{eq:ode} gives
\begin{equation}
 \dot{A}_{\mathrm{tot}}=j_4=k_+X_3-\frac{k_-A^2}{V},\qquad
 \dot B=j_1+j_2+j_3.
 \label{eq:balances}
\end{equation}
The first equation is the basis of the mechanism studied in this paper. Division turns one loaded complex into two templates and increases $\Atot$ by one; it is unimolecular, and its rate $k_+X_3$ does not depend explicitly on the volume. Fusion combines two free templates into one complex and decreases $\Atot$ by one; it is bimolecular, and its rate $k_-A^2/V$ is inversely proportional to the volume. Volume expansion therefore shifts the balance between the two by favoring division. Section~\ref{sec:limits} shows how a periodic change of volume turns this asymmetry into an enhancement of the cycle-averaged template number. The second equation shows that the assembled mass $B$ obeys a different balance: it changes only through the loading and unloading of food.

For the numerical examples we use
\begin{gather}
 k_1=k_2=k_3=k_{-1}=k_{-2}=1,\nonumber\\
 k_{-3}=0.01,\quad k_+=0.3,\quad k_-=3,\quad M=50,
 \label{eq:parameters}\\
 V(t)=50.5+49.5\sin(\omega t),\qquad 1\leq V\leq100.
 \label{eq:protocol}
\end{gather}
Equation~\eqref{eq:parameters} gives the baseline rate constants and the total amount of food units. Equation~\eqref{eq:protocol} is a sinusoidal volume cycle with angular frequency $\omega$ that spans a hundredfold range of volume. The rate constants are chosen to illustrate the mechanism, not to fit a specific chemical system. A fully loaded complex divides much faster than it unloads ($k_+=0.3$ versus $k_{-3}=0.01$), so the probability that it divides before unloading is $k_+/(k_++k_{-3})\approx0.97$. Section~\ref{sec:kinetic} shows how the enhancement depends on this competition.

Each reversible reaction obeys local detailed balance at the fixed temperature: its rate constants satisfy $k_e^+/k_e^-=\exp(-\boldsymbol{\nu}_e\cdot\boldsymbol{g})$, where $k_e^\pm$ are the forward and reverse rate constants of reaction $e$, $\boldsymbol{\nu}_e$ is its stoichiometric vector, and $\boldsymbol{g}$ collects the standard chemical potentials of the species in units of $\kb T$. For the baseline rate constants, one consistent choice is
\begin{equation}
 \begin{split}
 &(g_F,g_A,g_{X_1},g_{X_2},g_{X_3})\\
 &\qquad=(0,-\ln10,-\ln10,-\ln10,-\ln1000).
 \end{split}
 \label{eq:potentials}
\end{equation}
With the reference concentration $c^\circ$ defined above, the overall replication reaction $A+3F\rightarrow2A$ has the standard free-energy change corresponding to one replication cycle $\Delta g_{\rm rep}=g_A-3g_F=-\ln10\approx-2.3$ in units of $\kb T$, so replication is thermodynamically favorable under standard conditions in the baseline network. Section~\ref{sec:uphill} considers networks in which $\Delta g_{\rm rep}$ is positive; we call such replication uphill.

\section{Comparison with the best static equilibrium}
\label{sec:comparison}
To decide whether volume cycling enhances the template number, we need a reference: the equilibrium composition at every achievable fixed volume. At a fixed-volume equilibrium each forward reaction is balanced by its reverse, so all four net fluxes in Eq.~\eqref{eq:fluxes} vanish. For the baseline rate constants, and in terms of the concentrations $f=F/V$, $a=A/V$, and $x_i=X_i/V$, this gives
\begin{equation}
 a=10f^3,\quad x_1=af,\quad x_2=af^2,\quad x_3=100af^3.
 \label{eq:eqcomp}
\end{equation}
Substituting these relations into the conservation law~\eqref{eq:mass} leaves one equation for $f$:
\begin{equation}
 M/V=f+30f^3+40f^4+50f^5+6000f^6.
 \label{eq:eqmass}
\end{equation}
The right-hand side increases monotonically with $f$, so each volume has exactly one equilibrium in which templates are present. The state with food only and no templates is also stationary, but it is linearly unstable to a small template seed (supplementary material). Solving Eq.~\eqref{eq:eqmass} for each $V$ gives the equilibrium curve of every observable, such as the template number in Fig.~\ref{fig:main}(b). The supplementary material gives the corresponding calculation for arbitrary equilibrium constants.

For each observable $O$, we compare its average over a volume cycle with the largest equilibrium value attainable at any fixed volume in the allowed range $1\leq V\leq100$. We call the latter the best static value $O_{\mathrm{best}}$:
\begin{equation}
 O_{\mathrm{best}}=\max_{1\leq V\leq100}O_{\mathrm{eq}}(V),
 \qquad R_O=\frac{\avg{O}}{O_{\mathrm{best}}}.
 \label{eq:comparator}
\end{equation}
Here $O_{\mathrm{eq}}(V)$ is the equilibrium value of $O$ at the fixed volume $V$, and $\avg{O}$ is the average of $O(t)$ over one period after the periodic steady state has been reached. If $R_O>1$, volume cycling sustains more $O$ on average than any constant volume in the range. We then say that $O$ is enhanced by volume oscillation, and we call $R_O-1$ the enhancement. The best static value is attained at a different volume for each observable: the template number $\Atot$ has its maximum of $9.406$ at the volume $V_*=18.76$ [Fig.~\ref{fig:main}(b)], which we call the static optimum; the free templates $A$ are most abundant at one end of the range $V=100$; and the assembled mass $B$ is maximized at the other end $V=1$. The maximum of $\Atot$ is achieved inside the range because compression favors both the loading of templates and their fusion, whereas dilution favors both division and the release of food. The supplementary material confirms that this maximum is global over all $V>0$.

Under the sinusoidal cycle of Eq.~\eqref{eq:protocol}, the cycle-averaged template number is largest in our calculations near $\omega_{\mathrm b}=0.4293$, which we use as the benchmark. There $\avg{\Atot}=10.297$, which is $9.5\%$ above the best static value of $A_{\rm tot,best}=9.406$ [Fig.~\ref{fig:main}(b)]. Figure~\ref{fig:frequency}(a) shows the dependence on frequency. The periodic state is reproduced by two independent implementations and two numerical integrators. It is locally stable (its largest Floquet multiplier in magnitude at fixed $M$ is $0.17$) and is reached from both tested initial seeds, $A(0)=0.83$ and $A(0)=10^{-8}$ (supplementary material).

\begin{table}[tbp]
 \caption{Benchmark cycle at $\omega_{\mathrm b}=0.4293$. Each observable is compared with its own best static value over $1\leq V\leq100$, which is attained at $V=18.8$ for $\Atot$, $100$ for $A$, and $1$ for $B$.}
 \label{tab:observables}
 \begin{ruledtabular}
 \begin{tabular}{lrrr}
 Observable & Best static & Cycle mean & $R_O$\\
 $\Atot$ & 9.406 & 10.297 & 1.095\\
 $A$ & 4.889 & 4.489 & 0.918\\
 $B$ & 49.558 & 47.360 & 0.956
 \end{tabular}
 \end{ruledtabular}
\end{table}

The enhancement is specific to the template number: in the same cycle, neither the free templates $A$ nor the assembled mass $B$ exceeds its own best static value on average (Table~\ref{tab:observables}). The identity $B=3\Atot+L$ shows where the food units of the additional $\avg{\Atot}-A_{\rm tot,best}=0.8909$ templates come from. Compared with the equilibrium at $V_*$, the cycle holds more assembled mass ($\avg B=47.36$ instead of $45.20$) and slightly less bound food ($\avg L=16.47$ instead of $16.98$); these two changes account for about $81\%$ and $19\%$ of the additional templates, respectively. This is a balance of material, not yet an explanation. The next section explains why the cycle retains assembled mass and turns it into templates.

\section{Mechanism: why a finite period is needed}
\label{sec:limits}
\begin{figure*}[t]
 \centering\includegraphics[width=0.99\textwidth]{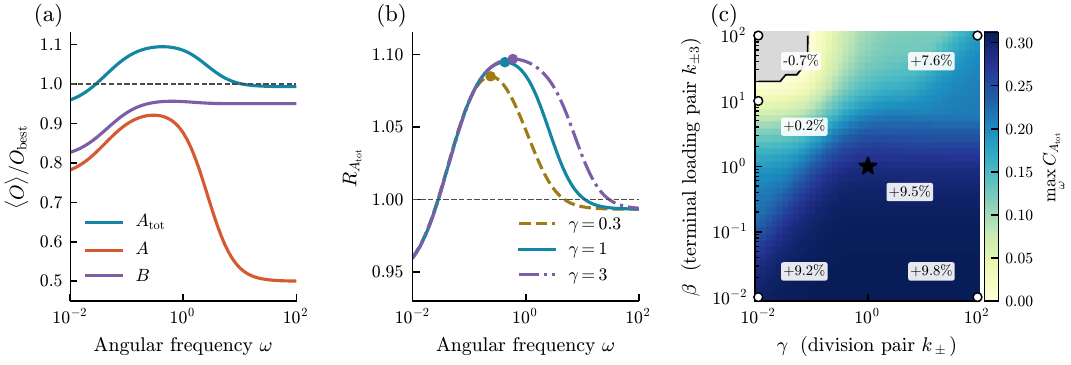}
 \caption{The enhancement requires finite-frequency driving and depends on reaction speeds. (a) Cycle averages of the template number $\Atot$, the free templates $A$, and the assembled mass $B$, each divided by its own best static value, as functions of the driving frequency. Only $R_{\Atot}$ exceeds one for the baseline rate constants. (b) Scaling both division rate constants by $\gamma$ leaves all equilibria unchanged but shifts the frequency of the largest enhancement. The maxima are at $\omega=0.240$, $0.429$, and $0.592$ for $\gamma=0.3$, $1$, and $3$, giving $R_{\Atot}=1.085$, $1.095$, and $1.097$. (c) Largest second-order response coefficient $C_{\Atot}$ (Sec.~\ref{sec:response}) over the tested frequencies when the terminal-loading pair is scaled by $\beta$ and the division pair by $\gamma$ (Sec.~\ref{sec:kinetic}). The $1681$ networks share the same equilibrium curve; the star marks the baseline. Gray indicates that the coefficient is not positive at any tested frequency. Labels give the enhancement $R_{\Atot}-1$ of the full cycle of Eq.~\eqref{eq:protocol} at six selected points.}
 \label{fig:frequency}
\end{figure*}

For the cycle of Eq.~\eqref{eq:protocol}, the enhancement appears only at intermediate driving frequencies [Fig.~\ref{fig:frequency}(a)]. To understand why, we first consider the two limits in which the volume changes much faster or much slower than the chemical reactions, and then follow one cycle at the benchmark frequency.

\emph{Very fast cycling.} The amounts barely change during one cycle, so each bimolecular rate is determined by the time average of $1/V$. All bimolecular terms in Eq.~\eqref{eq:fluxes} contain this factor, whereas the unimolecular terms have no explicit volume dependence. With $q(t)=1/V(t)$, the dynamics take the form
\begin{equation}
 \dot{\xx}=\rr_0(\xx)+q(t)\,\rr_1(\xx).
 \label{eq:affine}
\end{equation}
Here $\rr_0$ collects the unimolecular terms and $\rr_1$ the bimolecular terms of Eq.~\eqref{eq:ode}. In the limit of rapid driving, the averaging theorem\cite{Sanders2007} reduces these dynamics to the fixed-volume equations at the effective volume
\begin{equation}
 V_{\mathrm{eff}}=\frac{1}{\avg{1/V}}.
 \label{eq:veff}
\end{equation}
On the stable branch of Sec.~S4, the amounts approach their equilibrium values at $V_{\mathrm{eff}}$. This is the relaxed steady state of periodic-operation theory.\cite{BaileyHorn1971} Since $V_{\mathrm{eff}}$ lies between the minimum and the maximum of the imposed volume, cycling in this limit cannot raise any amount observable above its best static value. For our sinusoidal cycle, $V_{\mathrm{eff}}=10$ and $R_{\Atot}\to0.9934$. The argument holds for networks whose amount equations contain only the factors $V^0$ and $V^{-1}$; it does not extend directly to concentration observables or to higher-order reactions such as termolecular steps.

\emph{Very slow cycling.} The chemistry has time to relax to the equilibrium corresponding to each instantaneous volume. The average is then an average of equilibrium values, none of which can exceed the largest equilibrium value:
\begin{equation}
 \avg{O}\longrightarrow\avg{O_{\mathrm{eq}}[V(t)]}
 \leq\max_V O_{\mathrm{eq}}(V).
 \label{eq:slow}
\end{equation}
For the baseline waveform, this limit gives $R_{\Atot}\to0.9462$. Thus neither limit produces an enhancement.

\emph{Intermediate cycling.} When the driving period is comparable to the chemical relaxation times, the composition lags behind the changing volume. To see how this lag produces the enhancement, we follow one period of the benchmark cycle (Fig.~S1 of the supplementary material).

During compression, the factor $1/V$ increases for all bimolecular steps. Free templates fuse into fully loaded complexes $X_3$, so the template number decreases, and at small volume food units bind to templates, so the assembled mass $B$ is replenished. Near the minimum volume $\Atot$ reaches its lowest value, $8.8$, close to its equilibrium value at $V=1$.

During expansion, the factor $1/V$ decreases, whereas the unimolecular steps are not affected directly. The balance between division and fusion therefore shifts toward division [Eq.~\eqref{eq:balances}]: the fully loaded complexes divide, and $\Atot$ rises over the expansion half-cycle. It reaches $11.2$ at the maximum volume, where its equilibrium value is only $8.25$ [Fig.~S1(c)].

The template number can stay this far above equilibrium because the assembled mass does not follow the volume. At $V=100$, equilibrium would return about one third of the food units to free food. But assembled material is released only by unloading, and a fully loaded complex, the only abundant loaded species, divides much faster than it unloads ($k_+\gg k_{-3}$). Moreover, unloading does not remove a template; it eventually leaves a free template $A$. Fusion of two free templates, which expansion disfavors, immediately removes one template. The resulting complex usually divides again, restoring it. As a result, $B$ stays between $46.6$ and $48.9$ throughout the cycle, although its equilibrium value drops from $49.6$ at $V=1$ to $33.0$ at $V=100$. The cycle thus combines two features that no single fixed volume offers: the large assembled mass that compression produces, and the division of loaded complexes that expansion favors.

A single expansion shows the two time scales involved. If the volume is raised suddenly from $V=1$ to $V=100$ and then held fixed, the template number rises from its equilibrium value of $8.8$ to $11.5$ within about four time units, and it stays above the best static value of $9.4$ for about $120$ time units before it relaxes to its new equilibrium value of $8.25$. A cycle with the benchmark period $\tau=14.6$ compresses the system again long before this slow relaxation has progressed.

This picture suggests two conditions for a large enhancement. The driving should be fast compared with the release of assembled material, yet slow enough for loading, division, and fusion to follow the volume. And a fully loaded complex should be more likely to divide than to unload. These conditions favor the enhancement but do not by themselves guarantee $R_{\Atot}>1$; whether the cycle average exceeds the best static value depends on the full kinetic response, which the next two sections quantify.

The assembled mass itself is not enhanced. It increases only through food loading, which compression favors [Eq.~\eqref{eq:balances}], so its best static value already occurs at the smallest allowed volume, and the benchmark cycle gives $\avg{B}<B_{\mathrm{best}}$ (Table~\ref{tab:observables}).

\section{A local criterion: second-order response at the static optimum}
\label{sec:response}
The $9.5\%$ enhancement of Sec.~\ref{sec:comparison} was obtained numerically for one cycle of large amplitude. To show that the enhancement does not rely on a large amplitude or on an exactly sinusoidal waveform (Sec.~S6.2), we now consider weak oscillations about the static optimum $V_*$, the volume that already gives the largest equilibrium template number, and we calculate the resulting change of the cycle-averaged template number to second order in the oscillation amplitude. If this change is positive, an arbitrarily weak volume oscillation at that frequency raises the template number above its best static value. The frequency dependence of the change comes from the amplitudes and phase delays with which the species follow the volume, that is, from the lag described in Sec.~\ref{sec:limits}. This approach is used for periodically operated reactors\cite{Petkovska2010} and is known in optimal periodic control as the $\pi$-criterion.\cite{Bittanti1973,Guardabassi1974,BernsteinGilbert1980}

We impose a weak oscillation about $V_*$:
\begin{equation}
 V(t)=V_*[1+\epsilon\cos(\omega t)],\qquad |\epsilon|\ll1,
 \label{eq:weak}
\end{equation}
with the entire excursion kept inside $1\leq V\leq100$. Here $\epsilon$ is the fractional amplitude and $\omega$ is the angular frequency. We write $q_*=1/V_*$ and let $\xx_*$ denote the equilibrium composition at that volume. The calculation first finds the small oscillations in the species amounts, including their phase delays relative to the imposed volume change.

For compactness, let $J$ be the Jacobian of the vector field in Eq.~\eqref{eq:affine} at $(\xx_*,q_*)$, $\Hs$ its Hessian with respect to $\xx$, and $D\rr_1$ the Jacobian of the volume-dependent part $\rr_1$. The complex vector $\zz$ describes the amplitude and phase of the first-order response: the oscillating part of $\xx$ is $\epsilon\operatorname{Re}(\zz e^{i\omega t})$, with
\begin{equation}
 \zz=(i\omega I-J)^{-1}[-q_*\rr_1(\xx_*)].
 \label{eq:z}
\end{equation}
Here $I$ is the identity matrix. The first-order oscillation averages to zero over a cycle; the leading change in the \emph{mean} therefore appears at second order. For any observable that is linear in the amounts, $O=\cc^\mathsf{T}\xx$ with a constant vector $\cc$, such as $\Atot$, the result is
\begin{align}
 \avg{O}-O_*&=\epsilon^2 C_O(\omega)+\Oo(\epsilon^4),
 \label{eq:response}\\
 C_O(\omega)&=-\cc^\mathsf{T}J^{-1}\Big[
 \frac14\operatorname{Re}\Hs[\zz,\zz^*]\nonumber\\
 &\qquad\qquad-\frac{q_*}{2}D\rr_1\operatorname{Re}\zz
 +\frac{q_*}{2}\rr_1\Big].
 \label{eq:kernel}
\end{align}
Here $O_*=\cc^\mathsf{T}\xx_*$ is the equilibrium value of $O$ at $V_*$. A positive $C_O(\omega)$ means that a sufficiently weak oscillation raises the mean of $O$ above this value; a negative coefficient means that it lowers it. In Eq.~\eqref{eq:kernel}, $\Hs[\zz,\zz^*]$ has components $\sum_{jk}\Hs_{ijk}z_jz_k^*$, and $\zz^*$ denotes complex conjugation. All derivatives are evaluated at the static optimum. The expansion assumes that this stable equilibrium continues smoothly to a stable periodic state, as it does here because the eigenvalues of $J$ are negative. Odd powers of $\epsilon$ vanish: replacing $\epsilon$ by $-\epsilon$ merely shifts the cycle by half a period. The full derivation is in the supplementary material.

The expression for $C_O$ contains three contributions. The first accounts for nonlinear curvature in the reaction dynamics. The second describes how changes in composition correlate with the imposed changes in inverse volume. The third reflects the fact that the average of $1/V$ changes even when the average volume is held fixed. At an interior optimum of the static equilibrium curve,
\begin{equation}
 \frac{dO_{\mathrm{eq}}}{dq}=-\cc^\mathsf{T}J^{-1}\rr_1=0,
 \label{eq:optimum}
\end{equation}
so the third term does not contribute. In particular, when $O=\Atot$ and $O_*$ is its global static maximum, $C_{\Atot}(\omega)>0$ proves that a sufficiently weak oscillation at that frequency raises the cycle-averaged template number above its equilibrium value at every fixed volume in the allowed interval. The separate curvature and correlation terms depend on the choice of coordinates and should not be read as contributions of specific chemical reactions.

\begin{figure*}[t]
 \centering\includegraphics[width=0.97\textwidth]{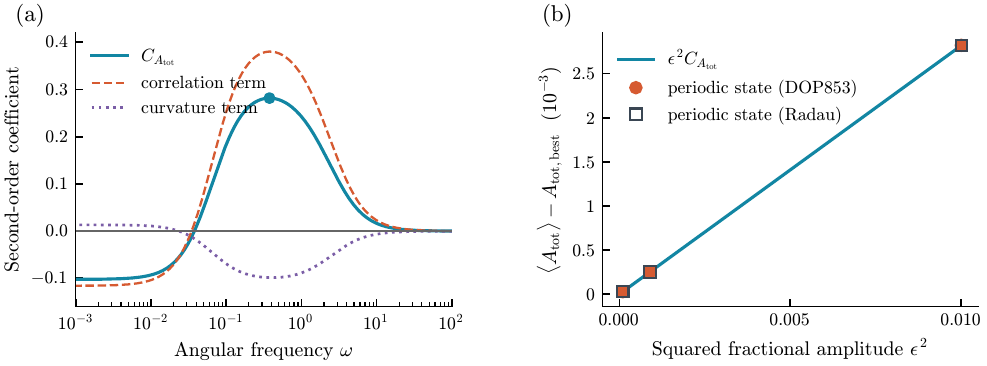}
 \caption{Response of the template number to weak volume oscillations about the static optimum $V_*$. (a) The second-order coefficient $C_{\Atot}(\omega)$ at $V_*=18.76$ and its two contributing terms; the mean-inverse-volume contribution vanishes at this optimum. A positive correlation term outweighs a negative curvature term near $\omega\approx0.4$. The maximum is $C_{\Atot}=0.282$ at $\omega=0.377$. (b) Direct simulations at $\omega=0.377$ confirm the predicted quadratic mean shift for $\epsilon=0.01$, $0.03$, and $0.1$, using two integrators.}
 \label{fig:response}
\end{figure*}

For the template number, the coefficient is largest at $\omega=0.377$, where $C_{\Atot}=0.282$ [Fig.~\ref{fig:response}(a)]. The curvature contribution is $-0.09859$, while the correlation contribution is $+0.38043$, leaving a positive total. At $\epsilon=0.01$, the predicted increase in mean template number is $2.818\times10^{-5}$, matching direct integration to within one part in $10^5$. The quadratic prediction also holds through $\epsilon=0.1$ [Fig.~\ref{fig:response}(b)]. For $O=\Atot$, the slow-driving coefficient is $C_{\Atot}(0)=V_*^2A_{\mathrm{tot,eq}}''(V_*)/4=-0.102$, consistent with oscillating slowly around a strict static maximum. The coefficient approaches zero in the fast-driving limit. Thus the weak-oscillation calculation establishes the enhancement independently of the large-amplitude simulation.

The Jacobian $J$ has four real, negative eigenvalues: $-0.0655$, $-0.850$, $-1.64$, and $-2.75$. Detailed balance makes the relaxation eigenvalues real (supplementary material), so the enhancement does not rely on an intrinsic chemical oscillation. Instead, it arises because the species follow the changing volume with different delays. The coefficient is largest at a frequency between the two slowest relaxation rates. This is the regime described in Sec.~\ref{sec:limits}: the oscillation is faster than the slowest relaxation, which mainly exchanges material between free food and the loaded complexes, and slower than the others.

\section{Kinetic asymmetry at fixed thermodynamics}
\label{sec:kinetic}
To separate the role of kinetics from that of thermodynamics, we change the reaction speeds without changing any equilibrium. An equilibrium constant depends only on the ratio of the forward and reverse rate constants. Multiplying both rate constants of one reversible step by the same factor therefore changes the speed of that step but leaves every fixed-volume equilibrium unchanged.

First, we scale the division and fusion rate constants together, $k_\pm\mapsto\gamma k_\pm$. The equilibrium curve stays the same, but the frequency of the largest enhancement changes [Fig.~\ref{fig:frequency}(b)]. For $\gamma=0.3$, $1$, and $3$, this frequency is $0.240$, $0.429$, and $0.592$, and the enhancement there is $8.5\%$, $9.5\%$, and $9.7\%$, respectively. Faster division and fusion thus shift the enhancement to faster driving, even though the equilibrium template numbers are exactly the same.

Next, we also scale the last loading step, $(k_3,k_{-3})\mapsto\beta(k_3,k_{-3})$. Together, the two scalings control what happens to a fully loaded complex $X_3$: it either divides, with rate constant $\gamma k_+$, or unloads, with rate constant $\beta k_{-3}$. The probability that it divides first is $\gamma k_+/(\gamma k_++\beta k_{-3})$.

Figure~\ref{fig:frequency}(c) shows the largest value of the second-order coefficient $C_{\Atot}$ over the tested frequencies for $1681$ combinations of $\beta$ and $\gamma$ between $10^{-2}$ and $10^2$. All combinations have the same equilibrium curve. When division is much more likely than unloading, the coefficient reaches about $0.31$. When unloading is fast and division is slow, it can be negative at all scanned frequencies. At $\beta=100$ and $\gamma=0.01$, for example, only about $0.3\%$ of the fully loaded complexes divide before unloading. In that case the full cycle over $1\leq V\leq100$ also shows no enhancement at any tested frequency, $10^{-3}\leq\omega\leq10^3$; in the limit of rapid driving, $R_{\Atot}\to0.993$.

The six finite-amplitude results marked in Fig.~\ref{fig:frequency}(c) support the same picture. The largest value of $R_{\Atot}-1$ over frequency ranges from $+9.8\%$ at $(\beta,\gamma)=(0.01,100)$ and $+9.2\%$ at $(0.01,0.01)$ to only $+0.2\%$ at $(10,0.01)$ and $-0.7\%$ at $(100,0.01)$. By contrast, making the first two loading steps $100$ times faster changes the largest second-order coefficient only from $0.28$ to $0.30$ (supplementary material).

These results show that the enhancement is controlled by kinetics and not by thermodynamics alone. Two networks with identical equilibrium template numbers at every fixed volume can respond differently to the same volume cycle because their rate constants differ, which is an example of kinetic asymmetry.\cite{Astumian2019} The results agree with the mechanism of Sec.~\ref{sec:limits}: the enhancement tends to be large when a fully loaded complex divides rather than unloads, so that the material assembled during compression is retained during expansion. The division probability alone, however, does not determine even the sign of the weak response (Sec.~S7).

\section{Templates whose replication is uphill}
\label{sec:uphill}
The baseline replication reaction $A+3F\rightarrow2A$ is thermodynamically favorable under standard conditions. For the origin-of-life question raised in the Introduction, the more relevant case is a template whose formation is unfavorable, that is, a high-free-energy molecule. To study whether volume cycling can also sustain such templates, we consider three variants of the network in which the standard free-energy change $\Delta g_{\rm rep}$ of the overall replication reaction is positive. Here uphill refers to this positive standard free-energy change; the actual direction of the reaction also depends on the concentrations. We find that uphill replication does not prevent the enhancement, and that the outcome depends on which reaction step is made unfavorable.

In network U1, we make the first two food-loading steps less favorable by increasing their reverse rate constants to $k_{-1}=k_{-2}=10$. Their equilibrium constants $K_i=k_i/k_{-i}$ become $K_1=K_2=0.1$, and the overall replication reaction becomes uphill with $\Delta g_{\rm rep}=\ln10\approx2.3$. Network U2 additionally reduces the third loading rate constant to $k_3=0.1$, which gives $\Delta g_{\rm rep}=4.6$. In both networks the division--fusion pair is unchanged, so a fully loaded complex $X_3$ still tends to divide before it unloads. Network U3 provides a different comparison: it reaches $\Delta g_{\rm rep}=2.3$ by increasing the fusion rate constant to $k_-=300$ instead of weakening food loading.

\begin{figure*}[t]
 \centering\includegraphics[width=0.97\textwidth]{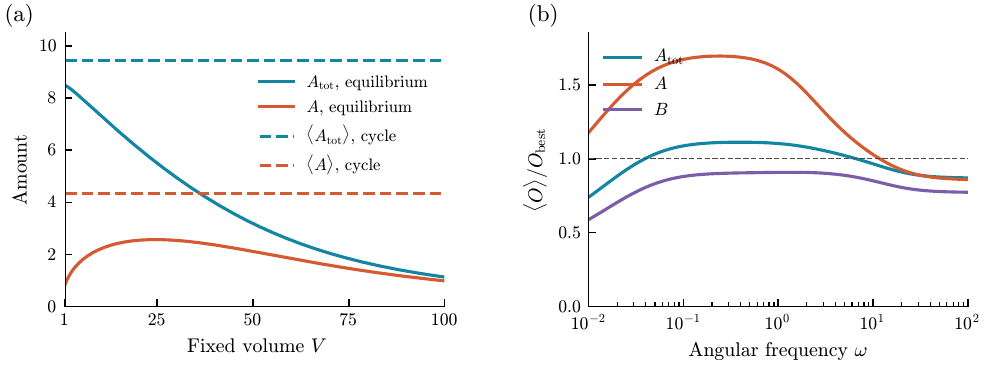}
 \caption{Volume cycling in the uphill network U1, where $k_{-1}=k_{-2}=10$ and replication is uphill by $2.3\,\kb T$. (a) Equilibrium values at fixed volume (solid curves) and cycle averages (dashed lines) of the template number $\Atot$ and of the free templates $A$. Each cycle average is shown at the frequency at which it is largest: $\omega=0.393$ for $\Atot$ and $0.237$ for $A$. (b) Cycle averages divided by the best static value of the same observable, as functions of the driving frequency. Free templates reach about $1.69$ times their best static value.}
 \label{fig:uphill}
\end{figure*}

\begin{table}[tbp]
 \caption{Baseline and uphill networks under the volume cycle of Eq.~\eqref{eq:protocol}, each evaluated at the frequency $\omega$ that maximizes $\avg{\Atot}$. The standard free-energy change of replication, $\Delta g_{\rm rep}$, is in units of $\kb T$. Each ratio $R_O$ refers to the best static value of the same observable. The mean excess free energy $\Delta\Phi$ and the work per cycle $W$ are defined in Sec.~\ref{sec:work} and are given in units of $N_0\kb T$.}
 \label{tab:uphill}
 \begin{ruledtabular}
 \begin{tabular}{lrrrrrrr}
 Network & $\Delta g_{\rm rep}$ & $\omega$ & $R_{\Atot}$ & $R_A$ & $R_B$ & $\Delta\Phi$ & $W$\\
 baseline & $-2.3$ & 0.429 & 1.095 & 0.918 & 0.956 & 4.7 & 6.4\\
 U1 & $+2.3$ & 0.393 & 1.111 & 1.686 & 0.904 & 22.9 & 6.6\\
 U2 & $+4.6$ & 0.229 & 0.999 & 2.326 & 0.805 & 32.1 & 8.1\\
 U3 & $+2.3$ & 1.312 & 0.910 & 1.131 & 0.880 & 9.7 & 2.0
 \end{tabular}
 \end{ruledtabular}
\end{table}

Network U1 shows that uphill replication does not rule out the enhancement. Its equilibrium template number decreases monotonically from $8.49$ at $V=1$ to $1.14$ at $V=100$, so the best static value is attained at the boundary $V=1$, and the second-order test of Sec.~\ref{sec:response}, which requires an interior maximum, does not apply to $\Atot$. The full cycle nevertheless gives $R_{\Atot}=1.111$, an enhancement of $11.1\%$ over the best static value (Table~\ref{tab:uphill} and Fig.~\ref{fig:uphill}). Even over all $V>0$, the equilibrium maximum of $8.504$ is below the cycle average of $9.43$ (Sec.~S8).

The enhancement of the free templates is larger. In U1, the best static value of $A$ is $2.57$, at $V=24.5$, and the cycle maintains about $1.69$ times this amount ($R_A=1.686$ at $\omega=0.393$ and $1.694$ at $\omega=0.237$). In the more strongly uphill network U2, free templates reach $2.33$ times their best static value. The two observables must be distinguished, however: in U2 the template number is not enhanced ($R_{\Atot}=0.999$), although the free templates are.

The explanation is the same as in Sec.~\ref{sec:limits}: during expansion, fully loaded complexes continue to divide, while fusion slows and little food is released. The comparison between U1 and U3 illustrates the importance of the individual steps. Both networks have the same standard free-energy change of replication, $+2.3\,\kb T$, yet U1 maintains $11.1\%$ more templates than its best static value, whereas U3 falls $9.0\%$ below it. The difference lies in which step is made unfavorable. Weakening food loading (U1) leaves the enhancement in place; strengthening fusion (U3) accelerates the only step that removes templates. The loss of enhancement in U3 is consistent with this mechanism. This comparison does not isolate fusion, since the equilibria of the intermediates also differ. Network U2 shows that weakening food loading further removes the enhancement of the template number, while the free templates remain strongly enhanced. The effect of volume cycling thus depends not on the free energy of replication alone, but on which reaction steps carry it and on which observable is considered.

Maintaining these populations away from equilibrium has an energetic cost. Relative to the equilibrium composition at the instantaneous volume, the mean excess free energy is $22.9\,N_0\kb T$ in U1 and $32.1\,N_0\kb T$ in U2, or about $0.5$ and $0.6\,\kb T$ per food unit. The osmotic work supplied per cycle is $6.6$ and $8.1\,N_0\kb T$, respectively. Section~\ref{sec:work} derives the energy balance behind these numbers.

\section{Work, dissipation, and stored free energy}
\label{sec:work}
We now return to the question of whether a volume cycle can serve as a thermodynamic resource. The system is closed to matter: no food and no templates enter or leave. A change of volume, however, does work on the solutes. In this section we show how this work maintains the composition away from equilibrium, even though no reaction carries a net flux when averaged over a cycle.

At fixed temperature, the dimensionless free energy of the ideal solute mixture is
\begin{equation}
 \Phi=\sum_s n_s\left[g_s+\ln\left(\frac{n_s}{V}\right)-1\right],
 \label{eq:freeenergy}
\end{equation}
where $s$ runs over food and all template-containing species. The physical free energy is $N_0\kb T\Phi$, and $g_s$ is the dimensionless standard chemical potential introduced in Sec.~\ref{sec:model}. The free energy depends both on chemical composition and on volume.

For each reaction $e$, let $v_e^+$ and $v_e^-$ denote its positive forward and reverse fluxes, so $j_e=v_e^+-v_e^-$. Local detailed balance gives a nonnegative, dimensionless entropy-production rate,\cite{RaoEsposito2016}
\begin{equation}
 \sigma=\sum_e(v_e^+-v_e^-)\ln\frac{v_e^+}{v_e^-}\geq0,
 \label{eq:entropy}
\end{equation}
whose physical entropy-production rate is $N_0\kb\sigma/t_0$. Differentiating Eq.~\eqref{eq:freeenergy} gives the free-energy balance
\begin{equation}
 \dot\Phi=-N_{\mathrm{tot}}\frac{d\ln V}{dt}-\sigma,
 \qquad N_{\mathrm{tot}}=F+A+X_1+X_2+X_3.
 \label{eq:balance}
\end{equation}

The term proportional to $d\ln V/dt$ represents work done on the solutes by changing the volume, while the $-\sigma$ term represents free energy dissipated as reversible chemical reactions proceed with unequal forward and reverse fluxes. Note that $N_{\mathrm{tot}}$ counts solute molecules, whereas the conserved quantity $M$ counts food units; the two are different.

In physical variables, $\mathcal V=V_0V$ and the ideal-solute osmotic pressure is $\Pi=N_0N_{\mathrm{tot}}\kb T/\mathcal V$. The corresponding work on the solutes is $-\oint\Pi\,d\mathcal V$. In an idealized piston model this work comes from compression and expansion; in a wet--dry setting it can be associated with environmental evaporation and rehydration. The model includes only this ideal-solute contribution, not every energetic cost of a real wet--dry cycle.

After one period $\tau$, the system returns to the same composition and volume, so its free energy has no net change. Integrating Eq.~\eqref{eq:balance} therefore gives
\begin{equation}
 \frac{W_{\mathrm{sol}}}{N_0\kb T}
 =-\oint N_{\mathrm{tot}}\,d\ln V
 =\int_0^\tau\sigma\,dt\geq0.
 \label{eq:cyclework}
\end{equation}
Thus the work supplied during each cycle is dissipated over that cycle. For the baseline protocol the dimensionless work and integrated entropy production agree numerically to $10^{-12}$ and equal $6.40$ per period $\tau=14.6$.

The driven composition also stores free energy. Let $\Phi_{\mathrm{eq}}(V)$ denote the free energy of the equilibrium composition at volume $V$, which is the lowest value of $\Phi$ at that volume. We define the mean excess free energy as $\Delta\Phi=\avg{\Phi-\Phi_{\mathrm{eq}}[V(t)]}$; for the baseline cycle $\Delta\Phi=4.7$. To relate the work to the enhancement, note that the $0.8909$ additional templates are a dimensionless amount and correspond to $0.8909\,N_0$ molecules. Dividing the work per cycle, $6.40\,N_0\kb T$, by this number gives about $7\,\kb T$ of work per cycle for each additional template. This ratio summarizes the maintenance cost for this protocol; it is not a universal formation energy per template. The distinction between maintaining a driven population and allowing it to relax is central to energy-storing dissipative systems.\cite{HorowitzZhouEngland2017,Penocchio2019,RagazzonPrins2018}

Dissipation does not require a persistent net reaction current. In a periodic state, each species returns to its starting amount, so integrating Eq.~\eqref{eq:ode} over a cycle gives $S\avg{\jj}=0$. Because $S$ is invertible in this network,
\begin{equation}
 \avg{j_e}=0\quad\text{for all four reactions}.
 \label{eq:zerocurrent}
\end{equation}
In other words, the forward and reverse conversions of each reaction balance when integrated over a complete cycle. They need not balance at each instant. Reactions can proceed forward and backward at different times, concentrations, and volumes, producing positive entropy even though their average net fluxes vanish. The no-pumping theorems concern integrated currents,\cite{SinitsynNemenman2007,Rahav2008,Mandal2011} whereas the enhancement found here is in a population: the number of templates present. A larger sustained population is therefore consistent with zero cycle-averaged net reaction flux and positive dissipation of work. In this sense the volume cycle acts as a thermodynamic resource: it supplies work, the reversible reactions dissipate it, and in return the system is held in a periodic state that contains, on average, more templates than at any fixed-volume equilibrium and more free energy than at equilibrium at the instantaneous volume.

\section{Discussion}
We have studied whether a periodic change of volume can sustain more self-replicating templates than any fixed volume. In a minimal, fully reversible model at constant temperature it can: the cycle-averaged template number exceeds the largest equilibrium value attainable at any fixed volume in the same range. The mechanism is the following. Division of a loaded complex is unimolecular, whereas fusion of two templates, the only step that removes a template, is bimolecular. Compression assembles material into loaded complexes. Expansion shifts the balance from fusion to division, and the assembled material is retained because a fully loaded complex divides much faster than it unloads. The cycle thereby combines the large assembled mass of the compressed state with the division of loaded complexes favored by expansion. The work done by the volume change is dissipated by the reactions; this is the thermodynamic cost of the enhancement.

Our analysis delimits this result. Neither the fast limit, equivalent to one effective constant volume, nor the slow limit, in which the system follows the equilibrium curve, exceeds the best static value. The second-order response shows that even weak oscillations about the static optimum produce an enhancement at suitable frequencies. Changing rate constants at fixed equilibrium constants shows that the enhancement depends in part on how likely loaded complexes are to divide before they unload. The uphill variants show that favorable replication thermodynamics is not required, although an enhancement of the free templates does not always imply an enhancement of the template number.

Several limitations should be noted. For the large-amplitude results we examined one sinusoidal waveform over one volume range, so the reported frequencies and enhancements are specific to this protocol. The balance of Eq.~\eqref{eq:balances} suggests that the waveform matters: a waveform that dwells at small and at large volume would give more time for loading and for division at reduced fusion, but prolonged compression also promotes fusion and prolonged expansion depletes the loaded complexes. The dynamics are deterministic mass-action kinetics and do not address the stochastic survival of an individual template. The rate constants define a model mechanism, not a calibrated chemical system. Finally, the thermodynamic accounting includes the ideal-solute osmotic work but not the full energetic cost of evaporation and rehydration; real drying may also change salt concentration, water activity, temperature, and molecular binding.\cite{Ianeselli2019,Ianeselli2022}

With respect to the origin-of-life question, the model shows that a volume cycle alone, without chemical fuel and without exchange of matter, can sustain templates above any equilibrium abundance, including templates whose formation is uphill. It does not describe how the first template forms, because the minimal model requires a seed; the enhancement persists, however, when a direct reversible route from food to template is added (Sec.~S9.2). At the benchmark frequency the enhancement is then $9.07\%$, with a mean net flux of $0.0041$ around the reaction cycle. The enhancement is also a property of the driven state: it is maintained only while the cycle continues, and at fixed volume the system relaxes back to equilibrium.

The results motivate three directions. First, templates with the same equilibrium constants but different reaction speeds can respond differently to a common environmental cycle. The coefficient in Eq.~\eqref{eq:kernel} provides a way to test that possibility, although this study does not simulate direct competition between different templates. Complementary theoretical work reports that periodic environmental driving can reverse the relative fitness of competing replicators through differences in their kinetic responses.\cite{Shiller2026} Together, these findings suggest that environmental fluctuations may influence both the abundance and the selection of self-replicating templates. Second, the uphill examples show how cycling can maintain otherwise unfavorable template populations above their best static abundance, with an explicit free-energy and work budget. Third, it remains to be determined which more general network structures permit such an enhancement. The structure used here, a unimolecular source and a bimolecular sink of the counted population together with slow release of the assembled material, indicates where to look. For a linear observable at a stable interior optimum, the response formula gives a quantitative test through linear solves over driving frequency when the amount equations are affine in $1/V$.

\section*{Supplementary Material}
The supplementary material contains the general equilibrium and static-optimization calculations, the fast- and slow-driving limits, the weak-forcing derivation, the thermodynamic balance, the kinetic map and the uphill networks in tabulated form, the variants with a direct $A\rightleftharpoons3F$ channel, and the numerical methods.

\begin{acknowledgments}
Z.L. acknowledges support from the Alfred
P. Sloan Foundation Matter-to-Life Theory Award under
Grant No. G-2025-25194. Z.L. also acknowledges insightful discussions with Prof. Jack W. Szostak at the University of Chicago. The authors acknowledge the use of Claude Fable 5.2 (Anthropic) for independent verification of the simulation results in this paper.
\end{acknowledgments}

\section*{Author Declarations}
\subsection*{Conflict of Interest}
The authors have no conflicts to disclose.
\subsection*{Author Contributions}
Andrew Shiller: Conceptualization (equal); Methodology (equal); Formal analysis (equal); Investigation (equal); Software (supporting); Visualization (equal); Writing -- original draft (equal); Writing -- review \& editing (equal).

Vincent Du: Conceptualization (equal); Methodology (equal); Formal analysis (equal); Investigation (equal); Software (equal); Data curation (equal); Visualization (equal); Writing -- original draft (equal); Writing -- review \& editing (equal).

Zhiyue Lu: Conceptualization (equal); Methodology (equal); Formal analysis (equal); Investigation (equal); Supervision (lead); Project administration (lead); Visualization (equal); Writing -- original draft (equal); Writing -- review \& editing (equal).

\section*{Data Availability}
The source code, numerical data, and figure-generation scripts supporting the findings of this study are publicly available on Zenodo at \url{https://doi.org/10.5281/zenodo.24952890}.

\bibliography{references}
\end{document}